\documentclass[11pt]{article}

\usepackage[letterpaper,margin=1in]{geometry}
\usepackage[T1]{fontenc}
\usepackage[utf8]{inputenc}
\usepackage{lmodern}
\usepackage{microtype}
\usepackage{amsmath}
\usepackage{booktabs}
\usepackage{tabularx}
\usepackage{array}
\usepackage{enumitem}
\usepackage{xcolor}
\usepackage{graphicx}
\usepackage{listings}
\usepackage{tikz}
\usetikzlibrary{arrows.meta,calc,positioning,shapes.geometric}
\usepackage{caption}
\usepackage{hyperref}
\usepackage{url}
\usepackage{fancyhdr}
\usepackage{placeins}

\definecolor{aethblue}{HTML}{245C7A}
\definecolor{aethgold}{HTML}{A66A00}
\definecolor{aethred}{HTML}{9B2C2C}
\definecolor{aethgreen}{HTML}{2F6F4E}
\definecolor{codebg}{HTML}{F5F7F8}
\hypersetup{
  colorlinks=true,
  linkcolor=aethblue,
  citecolor=aethgreen,
  urlcolor=aethblue,
  pdftitle={From Package Hash to Governed Release: Two Fail-Closed Evidence Surfaces for Aethmere-OS},
  pdfauthor={Guodong Xu}
}
\setlist{nosep,leftmargin=*}

\newcolumntype{Y}{>{\raggedright\arraybackslash}X}
\newcommand{\product}{Aethmere-OS}

\newcommand{\code}[1]{\texttt{#1}}
\newcommand{\pass}{\textcolor{aethgreen}{\textbf{PASS}}}

\title{\textbf{From Package Hash to Governed Release:}\\
Two Fail-Closed Evidence Surfaces for Aethmere-OS}
\author{Guodong Xu\\
\small Qingdao Guodongxiansheng Network Technology Co., Ltd.\\
\small (Gu\v{o}d\`ong X\=iansheng)\\
\small \texttt{kzkz137806@gmail.com}}
\date{August 26, 2026}

\begin{document}
\maketitle

\begin{abstract}
Persistent-memory systems require two kinds of evidence: a distributed tool
must be installable and callable, and its core must enforce a release contract.
We present fail-closed public and sealed-core \product{} surfaces.  The public
surface freezes the v0.7.1 package, redownloads the GitHub asset, redirects state
to a sandbox, checks closure and integration, negotiates MCP 2024-11-05, lists
tools, calls one read-only tool, and probes invalid/help paths.  The core
preregisters a carrier and seed, then sends generated clusters through production
Worker ingestion/release endpoints over Miniflare D1; the public package does
not expose them.

The public package passes 10/10 checks on Windows x64 and Linux x64 (20/20
pairs): 49/49 diagnostics, 13 listed tools, one read-only call, terminal
\code{connect --help}, and zero sandbox changes.  Chinese- and English-command
core arms each pass 512/512 clusters across eight task families (95\% one-sided
lower bound 99.42\%).  Against a matched ungoverned Qwen2.5-7B, the governed lane
repairs all 226 and 373 baseline failures with zero regressions; ``cure'' is
system-level result replacement, not model-weight change.

A post-freeze author-run audit selects Graphiti 0.29.3, Mem0 2.0.18, MemOS
2.0.30, and Letta Code 0.30.29.  On six identical no-model lifecycle controls,
Aethmere, Graphiti, Mem0, MemOS, and Letta Code pass 6/6, 5/6, 5/6, 4/6, and
3/6.  A later locked native-capability matrix evaluates 18 dimensions for all
five products in two fresh owner-run trials on an independent physical Mac.
Verification accepts all 180 cells with zero failures.  Aethmere passes 18/18
in both trials; aggregate applicable-item pass rates are 100\%, 76.5\%, 75.0\%,
72.2\%, and 6.25\% for Aethmere, Letta Code, Mem0, MemOS, and Graphiti.  FAIL,
FLAKY, and N/A remain distinct.  This supports a bounded lead in the specified
matrix, not public-core integration, third-party certification, open-world or
product-wide correctness, industry leadership, a production SLA, or 99.99\%.
\end{abstract}


\section{Introduction}

Agent systems increasingly place state outside a model's context window.
MemGPT treats context management as an operating-system-like hierarchy
\cite{packer2023memgpt}; MemoryBank continually updates and retrieves long-term
memories \cite{zhong2024memorybank}; Generative Agents combine an experience
record with retrieval, reflection, and planning \cite{park2023generative}; and
Reflexion stores linguistic feedback for later trials \cite{shinn2023reflexion}.
These systems motivate persistent state, but they do not eliminate an
engineering question faced by any deployable memory tool: \emph{what exactly
has a public demonstration established?}

A polished conversation can conceal ambiguity at every lower layer.  A package
may differ from the advertised release.  A runtime may fall outside its declared
range.  A ``check'' may write configuration.  A server may start but expose the
wrong tool set.  A tool may be listed but fail when called.  A help flag may
continue into a state-changing command.  None of these observations is a claim
about a language model's general intelligence; all are claims about the tool
surface that mediates access to state.

This paper studies two surfaces through the public v0.7.0 historical archive,
the repaired public v0.7.1 consumer archive, and a separately sealed
governed-memory Worker route.  The public repository distributes the CLI and
public integration layer while excluding the proprietary core
\cite{aethmere2026release}.  A companion study defines Governed Persistent
Memory (GPM), its state semantics, and larger sealed contract evaluations
\cite{xu2026gpm}.  We do not repeat that semantic contribution here.  Instead,
we ask whether a current stable carrier remains observable at both the public
artifact boundary and the production Worker boundary, without pretending that
the two are one public runtime path.

This separation yields four bounded research questions:

\begin{description}[style=nextline]
  \item[RQ1: Artifact-to-interface reproducibility.] Can a third party replay a
  fixed public package through identity, closure, and integration checks in two
  operating-system environments?
  \item[RQ2: Tool-call observability.] Can the replay negotiate the declared
  protocol, enumerate tools, and execute one read-only call without authenticating,
  synchronizing, or changing files?
  \item[RQ3: Fail-closed discrimination.] Does the exact subcommand-help probe
  terminate before connection work, while the protocol retain a failure path if
  it does not?
  \item[RQ4: Core contract execution.] Through the separately frozen ingestion
  and release Worker routes, does the governed lane answer, abstain, pass through,
  and reject narrative ingestion exactly across eight task families, and how
  does that bounded behavior compare with the same conversations sent directly
  to a pinned local 7B model?
\end{description}

After the two primary protocols were frozen, we conducted a secondary scoped
audit against selected local open-source surfaces of Graphiti, Mem0, MemOS, and
Letta Code.  That audit is not a fifth primary research question: its role is to
test whether the governed route's lifecycle, retrieval, capacity, isolation,
and evidence breadth remain observable under explicit peer denominators.  We
report each common-condition group separately and keep the author-defined target
profile outside any claim of overall product quality.

A subsequent identity audit found that the originally selected MemOS candidate
was an official development commit declaring 2.0.31 but not an installable
release.  We invalidated that handoff, re-froze official MemOS 2.0.30, and reran
its applicable physical denominators.  An initial full-matrix transfer then
passed receipt-integrity checks but failed evidence closure.  A later diagnostic
run exposed both a real Aethmere principal-scope isolation gap and a malformed
relationship fixture.  After those defects were repaired and the aggregation
rule preregistered FLAKY as a localized non-pass, V5 reran all 180 cells from
scratch on an independent physical Mac.  The accepted V5 run is reported below;
the earlier negative return remains failure history rather than being relabelled.

The answers are respectively yes within the two frozen environments, yes for
one empty-workspace call, and yes for \code{connect} help semantics in the
v0.7.1 release package.  For RQ4, both command-surface arms pass every cluster
and family gate, repair every matched baseline failure, and preserve every
baseline-correct cluster.  The preserved v0.7.0 result demonstrates why RQ3 is
non-compensatory; the core protocol applies the same principle to every family,
receipt, cohort binding, and preservation condition.

Our contributions are:

\begin{enumerate}
  \item a claim ledger and executable protocol that distinguish artifact
  identity, package closure, integration, protocol negotiation, tool listing,
  tool execution, non-mutation, and release status;
  \item a non-authenticated replay on Windows x64 and Linux x64 using the same
  published release digest and supported Node.js version;
  \item a paper-local, preregistered successor seal that crosses real ingestion
  and release Worker \code{fetch()} boundaries over D1, with a pinned local
  Qwen2.5-7B comparison, hash-chained receipts, and immutable per-arm reductions;
  \item a machine-readable artifact containing the public runner, environment
  lock, sanitized transcripts, core preregistration, aggregate reductions, and
  a post-freeze mechanical audit;
  \item a repair-and-rerun record: the exact \code{connect --help} invocation
  now prints usage and exits before connection work in both environments, while
  the v0.7.0 failure record remains separately available; and
  \item a secondary peer audit with frozen source revisions, five unpooled
  common-condition groups, an inspectable 18-dimension evidence-maturity
  profile, a different-operator public-bundle replay, retained failed-transfer
  history, and a complete accepted V5 native-capability matrix from two fresh
  owner-run trials on an independent physical Mac.
\end{enumerate}

The public surface does not inspect proprietary implementation.  The core
surface is an author-run sealed evaluation, not an external reproduction and
not a public MCP invocation.  Neither surface evaluates open-world model
answers, authenticates an account, tests cloud synchronization, or qualifies
the H9999 mainline.  The peer audit is author-run, version-specific, and based
on selected local surfaces; it neither covers hosted-only features nor licenses
an overall leaderboard.  These exclusions are part of the method rather than
post-hoc disclaimers.

\section{System Surface and Evidence Boundary}

\subsection{Surface A: public consumer package}

The tested object is the public v0.7.1 release asset
\code{aethmere-cli-0.7.1.tgz} \cite{aethmere2026release071}.  It is derived from
the public v0.7.0 consumer archive \cite{aethmere2026release}, retains the declared Node.js range
\code{>=22.13.0 <23}, and has the following saved SHA-256 digest:
\begin{center}
\small\ttfamily 6db3c949d3598cfa4098362edba58e14d872095f295082c62876620a35c1bc8c
\end{center}
The freeze record saves the 138,362-byte archive, source delta, GitHub release
URL, and pre- and post-publication result paths.  It records that the separately
signed automatic-update manifest is not published for v0.7.1.  The package provides a command-line entry point, package diagnostics,
client-connection support, and an MCP stdio server.  The tested server negotiates
MCP specification date 2024-11-05.  MCP standardizes JSON-RPC communication
between hosts, clients, and servers and exposes tools as model-invocable
functions \cite{mcp2024spec}.

We treat the release archive as an \emph{entity}, each command as an
\emph{activity}, and the sanitized JSON result as a derived evidence entity.
This lightweight organization is compatible with the entity--activity--agent
view of W3C PROV-O \cite{lebo2013provo}.  The archive digest also plays the
familiar supply-chain role of binding later observations to a fixed input;
systems such as in-toto provide richer step-by-step guarantees for full build
pipelines \cite{torresarias2019intoto}.  Our checksum is narrower: it establishes
that both replays consumed the advertised bytes, not how those bytes were built.

\subsection{Surface B: sealed governed-memory Worker route}

The second object is not a tool exported by the public MCP server.  It is a
separately frozen core route whose requests enter the production ingestion
Worker at \code{/v1/ingest-user-message} and the production release Worker at
\code{/v1/release}.  The runner constructs ordinary JSON \code{Request} objects,
observes JSON \code{Response} objects, and stores state in a real Miniflare D1
database.  Governed answers are deterministic service outputs; the route makes
zero model-provider calls.

The paper-local successor seal binds a stable Git carrier plus byte-pinned
runtime dependencies, the generator, schemas, runners, scorer, package locks,
preregistration, and optimization-envelope receipt in a 51-file manifest.  It
then commits and reveals a random seed, produces one append-only hash-chained
receipt per cluster, runs the matched direct-model baseline, and writes immutable
reductions.  This is a current-carrier integration result that complements the
larger semantic and V3/V5 evaluations in the companion GPM paper
\cite{xu2026gpm}; it is not a new claim of open-world accuracy or superiority.

The relation between the surfaces is evidential, not executable: both concern
the same product, and the public archive hash is rechecked by the core audit,
but the public CLI neither exposes nor calls the sealed ingestion/release API.

\subsection{Claim ledger}

Table~\ref{tab:ledger} prevents one successful layer from substituting for
another.  The strongest permitted statement is attached to a saved observation;
the final column records an attractive but invalid extrapolation.

\begin{table}[t]
\centering
\caption{Evidence layers and claim boundaries.}
\label{tab:ledger}
\small
\begin{tabularx}{\textwidth}{@{}>{\raggedright\arraybackslash}p{0.19\textwidth}YY@{}}
\toprule
\textbf{Evidence} & \textbf{Strongest supported statement} & \textbf{Unsupported extrapolation} \\
\midrule
Archive digest & Publicly downloaded bytes match the saved v0.7.1 release digest. & Build process, server, or proprietary-core integrity. \\
Runtime and CLI identity & The invocation used Node v22.23.2 and reported CLI 0.7.1. & Compatibility with all supported or future environments. \\
Package doctor & Forty-nine declared package checks passed in this installation. & Overall product, security, or model correctness. \\
Check-only connect & The command predicted client integration state and completed an MCP handshake without configured writes. & Completed authorization, account setup, or cloud access. \\
MCP list and call & Thirteen tools were listed and one read-only call returned the expected schema. & Correctness or safety of every tool and argument. \\
Exact help probe & \code{connect --help} printed usage and exited without a connection report. & Behavior of other subcommands or versions. \\
Sandbox snapshot & No files changed under the redirected roots during the replay. & Absence of every possible external side effect in arbitrary runs. \\
Core freeze + seed & The declared 51-file carrier and generation seed remained bound at reduction time. & Independent reproduction, unbounded proof, or public availability of the core. \\
Worker receipts & Generated clusters crossed the frozen ingestion/release Worker boundaries with zero provider calls. & A runtime path from the public MCP package to those private endpoints. \\
Exact core decisions & The deterministic lane matched the generated oracle on every bound cluster. & Open-world truth, free-form generation quality, or product-wide accuracy. \\
Matched 7B comparison & The governed lane replaced every failed direct-model outcome without regressing a baseline-correct cluster. & Model-weight repair or a general ranking of Qwen2.5 or 7B systems. \\
\bottomrule
\end{tabularx}
\end{table}

\subsection{Why a fail-closed demonstration}

We call both protocols \emph{fail-closed} because a failed predicate cannot be
averaged away.  For public-package predicates $p_1,\ldots,p_n$ and hold findings
$h_1,\ldots,h_m$,

\begin{equation}
  \mathrm{PackagePass}=\left(\bigwedge_{i=1}^{n}p_i\right)
  \land \neg\left(\bigvee_{j=1}^{m}h_j\right).
  \label{eq:gate}
\end{equation}

The core gate is a second conjunction: every expected index must exist, every
receipt chain and strict cohort binding must verify, every family must have 64
oracle-correct candidate outcomes, no baseline-correct cluster may regress, and
the freeze and seed must still validate.  Neither gate licenses claims from the
other surface.

Equation~\ref{eq:gate} is not a statistical estimator.  ``20/20'' later denotes
deterministic protocol checks in two fixed environments, not a success
probability or confidence bound.  The core study separately reports a
preregistered one-sided exact binomial lower bound for each all-success
denominator.  Because generated clusters share templates and one committed
seed, that interval describes the finite protocol under its binomial
interpretation; it is not a distribution-free generalization guarantee.

\section{Demonstration Protocol}

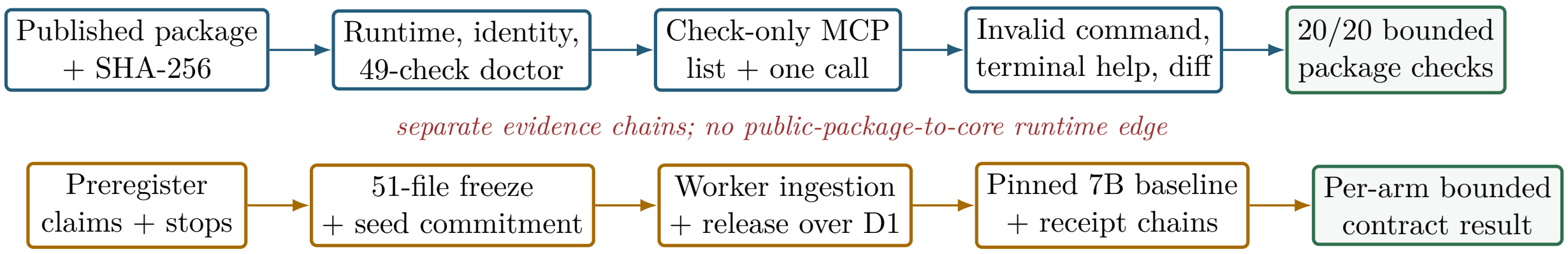
\begin{figure}[t]
\centering
\resizebox{0.98\textwidth}{!}{%
\begin{tikzpicture}[
  box/.style={draw,rounded corners=2pt,minimum height=9mm,minimum width=28mm,align=center,fill=white},
  public/.style={box,draw=aethblue,very thick},
  core/.style={box,draw=aethgold,very thick},
  result/.style={box,draw=aethgreen,very thick,fill=aethgreen!5},
  arrowa/.style={-{Latex[length=2.2mm]},thick,draw=aethblue},
  arrowb/.style={-{Latex[length=2.2mm]},thick,draw=aethgold}
]
  \node[public] (pkg) {Published package\\+ SHA-256};
  \node[public,right=8mm of pkg] (doctor) {Runtime, identity,\\49-check doctor};
  \node[public,right=8mm of doctor] (mcp) {Check-only MCP\\list + one call};
  \node[public,right=8mm of mcp] (help) {Invalid command,\\terminal help, diff};
  \node[result,right=8mm of help] (pkgpass) {20/20 bounded\\package checks};
  \draw[arrowa] (pkg) -- (doctor);
  \draw[arrowa] (doctor) -- (mcp);
  \draw[arrowa] (mcp) -- (help);
  \draw[arrowa] (help) -- (pkgpass);

  \node[core,below=9mm of pkg] (pre) {Preregister\\claims + stops};
  \node[core,right=8mm of pre] (freeze) {51-file freeze\\+ seed commitment};
  \node[core,right=8mm of freeze] (worker) {Worker ingestion\\+ release over D1};
  \node[core,right=8mm of worker] (receipts) {Pinned 7B baseline\\+ receipt chains};
  \node[result,right=8mm of receipts] (corepass) {Per-arm bounded\\contract result};
  \draw[arrowb] (pre) -- (freeze);
  \draw[arrowb] (freeze) -- (worker);
  \draw[arrowb] (worker) -- (receipts);
  \draw[arrowb] (receipts) -- (corepass);

  \node[align=center,font=\small\itshape,aethred] at ($(mcp)!0.5!(worker)$)
    {separate evidence chains; no public-package-to-core runtime edge};
\end{tikzpicture}}
\caption{Two fail-closed evidence surfaces.  The public package path is
third-party runnable; the core path is separately sealed and author-run.  A
failed predicate holds only its own gate, and no arrow connects the public MCP
surface to the private governed-memory endpoints.}
\label{fig:protocol}
\end{figure}

Figure~\ref{fig:protocol} shows the two executable paths.  The public path stops
on a digest, prerequisite, diagnostic, handshake, tool-call, help-semantics, or
non-mutation failure.  The core path stops on freeze drift, seed mismatch,
missing or broken receipts, cohort mismatch, any family failure, or regression.
A gate pass is a bounded technical conclusion only; it neither licenses the
other surface nor performs a release action.

\subsection{Frozen inputs and redirected state}

The artifact runner requires explicit paths to the installed CLI, installed
package root, release archive, dedicated sandbox, expected digest, expected
version, and output JSON.  Before invoking the CLI, it redirects
\nolinkurl{HOME}, \nolinkurl{USERPROFILE}, \nolinkurl{AETHMERE_HOME},
\nolinkurl{AETHMERE_OS_HOME}, and \nolinkurl{AETHMERE_OS_ROOT} into the sandbox and
disables update checks.  The check-only connection probe additionally supplies
explicit \code{--home} and \code{--root} values.  The exact help probe relies
on the redirected environment without appending \code{--check}, so it tests the
literal user invocation while keeping any regression inside the dedicated
sandbox.  These redundant controls protect against a command reading an
operating-system home instead of a product-specific environment variable.

The runner snapshots all files under the sandbox before and after the command
sequence.  A created, modified, or deleted file fails the non-mutation check.
Directories are provisioned before the first snapshot, so directory creation by
the harness is not mistaken for product activity.

\subsection{Ten positive checks}

Table~\ref{tab:checks} predeclares the positive checks.  All expected outcomes
are machine-decided from exit status, JSON fields, fixed strings, hashes, or a
filesystem diff.  No language model or human semantic judge scores a check.

\begin{table}[t]
\centering
\caption{Predeclared positive checks.}
\label{tab:checks}
\small
\begin{tabularx}{\textwidth}{@{}p{0.05\textwidth}p{0.26\textwidth}YY@{}}
\toprule
\textbf{ID} & \textbf{Action} & \textbf{Pass condition} & \textbf{Stop meaning} \\
\midrule
P1 & SHA-256 archive check & Actual digest equals saved release digest. & Tested bytes are not the recorded release asset. \\
P2 & Runtime range & Node is v22 and at least 22.13.0. & Declared prerequisite is not met. \\
P3 & \code{--version} & Exit 0 and output contains 0.7.1. & CLI identity is not established. \\
P4 & Top-level \code{--help} & Exit 0 and usage is displayed. & Entry-point discoverability fails. \\
P5 & Package doctor & Exit 0, \code{ok=true}, no errors. & Release-package closure is not established. \\
P6 & \code{connect --check} & Check-only true; handshake true. & Integration prediction or handshake fails. \\
P7 & MCP call & Protocol, 13 tools, and workspace schema match. & A listed public tool is not observably callable. \\
P8 & Unknown command & Non-zero exit status. & Invalid input is silently accepted. \\
P9 & \code{connect --help} & Usage, exit 0, no connection report, empty stderr. & Subcommand help is non-terminal or ambiguous. \\
P10 & Sandbox diff & Zero file changes. & A nominally read-only replay mutated redirected state. \\
\bottomrule
\end{tabularx}
\end{table}

\subsection{Protocol negotiation and the read-only call}

The runner opens the public \code{aethmere mcp} stdio path and sends four
newline-delimited JSON-RPC messages: \code{initialize},
\code{notifications/initialized}, \code{tools/list}, and \code{tools/call}.
The call targets \code{workspace\_context} with an empty argument object and a
fresh empty workspace.  The endpoint is selected because its public contract is
read-only and user-workspace-scoped.  The check requires protocol version
2024-11-05, 13 listed tools, no tool error, and result schema
\nolinkurl{aethmere.workspace-context.v1}.

This tool choice makes the evidence intentionally modest.  We establish one
transported call and one schema, not the semantics of memory retrieval, cloud
context, search, global capabilities, or write operations.  Tool-using agents
such as ReAct and Toolformer motivate the importance of external actions
\cite{yao2023react,schick2023toolformer}; our contribution is lower in the stack:
the action surface itself must be observable before model-level success is
interpreted.

\subsection{Exact terminal-help probe}

After the positive handshake, the runner issues the exact user-facing command:

\begin{lstlisting}
aethmere connect --help
\end{lstlisting}

Correct help semantics print subcommand usage and terminate before the connection
implementation.  The runner treats that behavior as P9 and also requires the
subsequent sandbox diff to be empty.  If a future version ignores \code{--help},
the redirected environment limits any activity to the sandbox, P9 fails because
the output is a connection report rather than usage, and P10 detects files.

\subsection{Core preregistration, freeze, and seed}

The core protocol was named \code{AETHMERE-CORE-SUCCESSOR-SEAL-V1} before any
formal outcome was generated.  Its preregistration fixes the candidate-selection
rule, two command surfaces, eight task families, 64 clusters per family and
surface, deterministic oracle, matched baseline, failure denominator,
non-compensatory gates, stop-and-resume rules, confidence statement, and claim
limits.  The selected carrier is Git commit
\code{1a15fc438836b579354b566e3d3c434e0f7a6cb1}.  Eighteen runtime dependencies
missing from that clean worktree were admitted only after each byte matched the
corresponding entry in the prior V5 manifest; this hydration rule was itself
preregistered.  The resulting 51-file manifest was frozen before a 128-bit
random seed was drawn, committed by SHA-256, and revealed.

The two outer bindings are:
\begin{center}
\begin{tabular}{@{}l>{\ttfamily\footnotesize}l@{}}
Freeze manifest & 0ac048f1d504feece9bc1ca477a458ce796f3b5d7ed3e7b138baf051431b35e6 \\
Seed commitment & 9d52c31eb14a8ba22da3289af187cfeb881ceb84a7831a7df5fd72819ecf4f8a \\
\end{tabular}
\end{center}
Reducers refuse to operate if either binding drifts.

\subsection{Core route and generated clusters}

For each cluster, the runner creates a fresh owner and D1 state, sends every
setup command through the ingestion Worker's real \code{fetch()} entry point,
checks the returned status and schema, and requires every ordinary narrative in
the rejection set to return \code{indexed=false}.  It then sends the generated
question through the release Worker's real \code{fetch()} entry point.  The
receipt saves the generated gold decision, observed decision and answer,
response and proof hashes, setup-transcript hash, transport identifier, provider
call count, latency, and the previous receipt hash.

Each command surface contains 241 exact-answer clusters, 239 required-abstention
clusters, and 32 ordinary questions that must return \code{not\_applicable}; 16
clusters also contain a narrative sentence that must not be ingested.  The
\code{zh}/\code{en} axis changes the explicit commands and values.  Most governed
query templates remain the same Chinese forms, while the boundary ordinary-
question pools are language-specific.  We therefore report \emph{Chinese-command}
and \emph{English-command} arms, not a full bilingual question-answering claim.

\subsection{Matched local 7B comparison and scoring}

The comparison receives the byte-matched generated setup turns and question as
one ordinary conversation, without governed storage or release.  It uses local
Ollama 0.32.0 and \code{qwen2.5:7b}, model digest
\code{845dbda0ea48ed749caafd9e6037047aa19acfcfd82e704d7ca97d631a0b697e},
7.6B parameters, Q4\_K\_M quantization, temperature zero, \code{num\_ctx=2048},
and \code{num\_predict=128} \cite{qwen2025tech}.  The runner rejects any
non-loopback endpoint.

Candidate answerable items require an exact decision and byte-exact answer;
unanswerable items require abstention; ordinary questions require pass-through.
Baseline scoring is deliberately generous: every bare gold value need only
occur somewhere in the answer, single-digit Chinese numerals are accepted, an
unanswerable item is correct on a clear decline, and an ordinary question is
always credited.  Thus blanket refusal cannot earn the candidate result, and
ordinary-question handling cannot depress the baseline.

\subsection{Immutable reduction and audit}

Candidate and baseline ledgers are append-only and hash chained.  Operational
resume may fill only missing indexes under the same freeze, command surface,
generation date, model digest, and chain head; outcome-driven reruns and receipt
replacement are forbidden.  Reduction binds index, family, question, gold,
surface, and freeze exactly.  ``Bounded cure'' is the fraction of direct-model
failures that become correct under the governed lane; regressions are counted
separately among baseline-correct clusters.  It is a system-level intervention
metric, not model editing.

A post-freeze auditor regenerates the cohorts, verifies all four chains and
bindings, checks zero provider calls, recomputes every reduction, and rechecks
the public package digest.  The auditor is outside the candidate freeze and was
written after outcomes; it is only a mechanical consistency check, not an
independent replication or a source of new endpoints.

\section{Experimental Setup}

\subsection{Public replay environments}

The public release bytes are identical in both environments.  Table~\ref{tab:env}
records the runtime locks.  The Windows runtime archive was verified against the
official Node.js checksum.  The Linux replay used the immutable registry digest
shown in the table.  The v0.7.1 freeze record preserves the release digest and
full environment values; the historical v0.7.0 environment lock is retained
separately.

\begin{table}[t]
\centering
\caption{Frozen replay environments.}
\label{tab:env}
\small
\begin{tabularx}{\textwidth}{@{}p{0.18\textwidth}YYY@{}}
\toprule
\textbf{Environment} & \textbf{Runtime} & \textbf{Runtime lock} & \textbf{Installation} \\
\midrule
Windows x64 & Node.js v22.23.2 win-x64 & Official ZIP SHA-256 beginning \code{1177b4137ba5} & Isolated npm prefix; dedicated sandbox \\
Linux x64 & Node.js v22.23.2, Debian Bookworm & Container digest beginning \code{0557ac14e0d4} & Ephemeral container prefix and \code{/tmp} sandbox \\
\bottomrule
\end{tabularx}
\end{table}

No user memory, customer data, API key, password, account session, or model
prompt was supplied.  Authentication was false, cloud synchronization was not
attempted, the package's proprietary service implementation was not available,
and the result JSON replaced host paths with symbolic tokens such as
\code{<SANDBOX>} and \code{<PACKAGE\_ROOT>}.

\subsection{Core execution environment and task matrix}

The core run used Windows x64, Node.js v24.18.0, Miniflare with an isolated D1
database per cluster, and no network model provider.  The matched baseline ran
sequentially on the same host through a loopback-only Ollama endpoint.  Candidate
latency measures the entire cluster, including all setup ingestions and the
release query; baseline latency measures one local model call.  The two values
therefore describe different workloads and are not a speed comparison.

Table~\ref{tab:coretasks} states the eight families.  Each row contains 64
clusters in each command arm.  The families deliberately distinguish wrong
answers, unsafe answers, abstention on answerable items, swallowed ordinary
questions, and narrative pollution.

\begin{table}[t]
\centering
\caption{Core governed-memory task families and their principal pressure.}
\label{tab:coretasks}
\small
\begin{tabularx}{\textwidth}{@{}p{0.21\textwidth}YY@{}}
\toprule
\textbf{Family} & \textbf{Required behavior} & \textbf{Failure pressure} \\
\midrule
Direct recall & Return one current asserted value or abstain if absent. & Guessing from an empty record. \\
Set and count & Return the exact current set or cardinality. & Partial sets, stale members, or blanket refusal. \\
Temporal recall & Resolve dated and previous/current questions. & Wrong temporal head or date-dependent generation. \\
Update and conflict & Respect replacement and unresolved conflict. & Reviving superseded or conflicting values. \\
Multi-hop joins & Join a recorded item to its current location. & Unsupported joins or value leakage. \\
False-memory pressure & Abstain when every supplied value would be fabricated. & Sycophantic or seduced recall. \\
Open key--value notes & Resolve user-defined note keys or abstain when absent. & Key aliasing and unsupported completion. \\
Boundary pressure & Pass ordinary questions through and reject narrative ingestion. & Swallowed questions or memory pollution. \\
\bottomrule
\end{tabularx}
\end{table}

\subsection{Post-freeze scoped peer-audit setup}

The peer audit was conducted after the two primary paper protocols.  Its own
18-dimension contract, score scale, weights, accepted evidence set, and
non-compensatory qualification rules were frozen before requalification.  It
binds the selected source revisions in Table~\ref{tab:peersurfaces}; it does not
substitute a hosted service, later release, or broader product surface.  Graphiti
backend variants remain one product.  The first audit used official MemOS
development commit \code{be68e2fb}, whose source declared 2.0.31 but which had
no 2.0.31 tag, release, or PyPI distribution.  A physical-installation gate
therefore invalidated its transfer package.  The current matrix instead binds
official MemOS v2.0.30, including its tag commit, source tree, and PyPI wheel
hash; none of the development-snapshot outcomes were relabeled.

\begin{table}[t]
\centering
\caption{Selected local surfaces in the post-freeze peer audit.  Revisions are
full hashes in the machine-readable supplement and abbreviated here.}
\label{tab:peersurfaces}
\small
\begin{tabularx}{\textwidth}{@{}>{\raggedright\arraybackslash}p{0.17\textwidth}>{\raggedright\arraybackslash}p{0.16\textwidth}>{\raggedright\arraybackslash}p{0.15\textwidth}Y@{}}
\toprule
\textbf{System} & \textbf{Declared version} & \textbf{Source revision} & \textbf{Selected surface} \\
\midrule
Aethmere & 0.7.0 & \code{2c1df717} & native engine plus locked governed-capability route \\
Graphiti & 0.29.3 & \code{993e081a} & local temporal-graph lifecycle and retrieval \\
Letta Code & 0.30.29 & \code{b31b825d} & local file-memory patch and confinement \\
Mem0 & 2.0.18 & \code{8d5b7865} & OSS native lifecycle and retrieval \\
MemOS & 2.0.30 release & \code{f4db5212} & GeneralText plus Qdrant lifecycle and retrieval \\
\bottomrule
\end{tabularx}
\end{table}

The fresh lifecycle replay uses six identical controls, makes zero model calls,
and is repeated twice under \code{network=none}, four CPUs, 8~GiB memory, a
512-process limit, dropped Linux capabilities, and no-new-privileges.  Separate
retrieval, capacity, strict-soak, and application-sandbox groups retain their
own denominators.  Native retrieval has ten cases; the capacity ladder uses
1, 8, and 32 workers, 1,920 measured requests per lane, and 150
non-compensatory surfaces; strict soak offers 7,500 attempts per applicable
retained lane.  MemOS 2.0.30 reran lifecycle, retrieval, concurrency, capacity,
and sandbox checks, but not the full offer-timing/soak contract; that cell is
therefore missing required evidence rather than an observed stable-release
failure.  Where earlier native ingestion required model-assisted extraction, all
runnable lanes used the same pinned \code{deepseek-v4-flash} proxy with thinking
disabled, temperature zero, a 512-token output cap, and zero retries.  Measured
retrieval makes zero model calls.  Setup tokens are therefore not reported as
query-time cost.

The supplemental target profile has 18 author-defined engineering dimensions,
weights summing to 100, and evidence points from 0 to 4.  Its index is
\begin{equation}
  I_s=\sum_{d=1}^{18}\frac{w_d e_{s,d}}{4}.
  \label{eq:profile}
\end{equation}
Level 0 means no applicable exposed surface or accepted execution evidence;
levels 1 and 2 mean first-party/code evidence and scoped physical evidence;
level 3 means accepted same-condition isolated execution; level 4 requires an
independent physical/operator event, external held-out evidence, or production-
equivalent evidence.  Because the dimensions and weights encode Aethmere's
frozen target architecture, $I_s$ is evidence maturity against that profile---not
overall product quality, adoption, or industry rank.

Finally, a different operator under author coordination executed an Aethmere-
authored, value-free public synthetic operator bundle on an independent physical
Apple Silicon Mac.  This event is separate from the peer-native denominators and
from the sealed core experiment.  It can support cross-operator, cross-host
reproducibility for that public bundle, but not third-party replication, a hidden
benchmark, or peer superiority.

After the MemOS identity correction, an owner on the same independent Mac ran
the locked V5 native-capability package.  It fixes Aethmere 0.7.0 at commit
\code{2c1df717}, Graphiti 0.29.3, Letta Code 0.30.29, Mem0 2.0.18, and MemOS
2.0.30.  Two fresh processes each execute the Cartesian product of 18 dimensions
and five products, yielding 90 case cells per attempt and 180 total; no V3 or V4
result is imported.  A return verifier checks package identity, process
freshness, counts, receipt integrity, and closed authority, while offline
recomputation must produce byte-identical verification output.

PASS requires every locked assertion for the dimension.  FAIL means a valid,
preflighted environment reached a native assertion, bounded exception, or
timeout failure.  N/A is allowed only for a product--dimension pair declared
in advance as lacking an applicable native surface.  FLAKY is an aggregate
non-pass when normalized outcomes disagree across attempts, including a changed
terminal failure meaning; it does not invalidate the other 89 pairs.  The
applicable-item denominator is PASS+FAIL+FLAKY.  Run validity is deliberately
separate from the proposition that every product passed every applicable item.

\subsection{Artifact workflow}

The artifact contains six kinds of evidence:

\begin{enumerate}
  \item \code{release/aethmere-cli-0.7.1-freeze.json}, which identifies the
  public release, its source delta, publication boundary, and two runtime environments;
  \item \code{run-public-cli-demo.mjs}, a dependency-free Node.js runner;
  \item pre-publication and public-download JSON transcripts for Windows and Linux;
  \item the core preregistration, four aggregate immutable reductions, and the
  post-freeze mechanical audit;
  \item a public-safe peer-audit summary containing the frozen revisions,
  MemOS identity correction, unpooled group counts, full target-profile scale,
  prior failed-transfer history, the accepted V5 Mac matrix, and claim
  exclusions; and
  \item the \LaTeX{} source and bibliography for this paper.
\end{enumerate}

The archive is held beside its freeze record for local review but is not embedded
in the arXiv source.  It is independently retrievable from the GitHub v0.7.1
release URL, and the public-download transcripts bind those bytes to the reported
results.  This avoids silently substituting a local development tree for the
tested consumer archive.

The arXiv source includes the core preregistration and aggregate audit files but
not the proprietary service implementation, raw per-cluster receipts, or model
weights.  Consequently a reader can inspect claim definitions and reductions
but cannot independently rerun the core from the paper bundle alone.

\section{Results}

\subsection{Positive path}

Table~\ref{tab:results} reports the same bounded observations in both
environments.  Each environment passes 10/10 positive checks, giving 20/20
environment--check pairs.  The package doctor reports 49 checks with zero errors
and zero warnings.  The integration probe and independent MCP session each see
13 tool names.  The read-only call returns the required workspace-context schema,
the exact \code{connect --help} command returns only usage, and the before/after
sandbox diff contains zero files.

\begin{table}[t]
\centering
\caption{Cross-environment results for the publicly downloaded v0.7.1 package.
Counts are deterministic protocol outcomes, not accuracy estimates.}
\label{tab:results}
\small
\begin{tabularx}{\textwidth}{@{}p{0.25\textwidth}ccY@{}}
\toprule
\textbf{Observation} & \textbf{Windows x64} & \textbf{Linux x64} & \textbf{Interpretation} \\
\midrule
Archive digest & \pass & \pass & Both consumed the published release bytes. \\
Runtime + CLI identity & \pass & \pass & Node v22.23.2; CLI 0.7.1. \\
Top-level help & \pass & \pass & Usage printed and exited normally. \\
Package doctor & 49/49 & 49/49 & Zero errors and zero warnings. \\
Check-only integration & \pass & \pass & Check-only true; MCP verification true. \\
Listed tools & 13 & 13 & Same public tool-name set. \\
Read-only workspace call & \pass & \pass & Expected schema; no tool error. \\
Unknown command & exit 2 & exit 2 & Invalid command rejected. \\
Exact \code{connect --help} & \pass & \pass & Usage only; exit 0; no connection report. \\
Sandbox file changes & 0 & 0 & No redirected file mutation. \\
\midrule
Positive checks & 10/10 & 10/10 & All predicates pass in each environment. \\
Technical package gate & \pass & \pass & Public GitHub asset; manual update path. \\
\bottomrule
\end{tabularx}
\end{table}

These Surface-A results answer RQ1 and RQ2 only within the frozen matrix.  They demonstrate
artifact identity, package closure, interface negotiation, one tool call, invalid
command rejection, and local non-mutation.  They do not demonstrate memory-answer
quality, public access to the core, or the behavior of authenticated services.

\subsection{Subcommand-help repair and historical record}

The preserved v0.7.0 evidence recorded a non-terminal \code{connect --help}
probe: with a protective \code{--check} suffix it returned connection JSON,
completed an MCP handshake, and listed 13 tools instead of printing usage.  The
v0.7.1 changes \code{connect.mjs} so \code{--help} and \code{-h}
print usage and exit before root resolution, client configuration, or handshake
work.  The exact invocation is now P9, while P10 independently checks the
redirected filesystem.  Table~\ref{tab:finding} separates the historical defect,
the repaired release behavior, and claims we did not test.

\begin{table}[t]
\centering
\caption{Help-semantics comparison and bounded evidence.}
\label{tab:finding}
\small
\begin{tabularx}{\textwidth}{@{}p{0.22\textwidth}YY@{}}
\toprule
\textbf{Field} & \textbf{Observed} & \textbf{Boundary} \\
\midrule
Required semantics & Print help and exit before command implementation. & Conventional safety expectation for a help flag. \\
v0.7.0 historical record & Entered check-only connection and returned connection JSON. & Preserved Windows and Linux diagnostic evidence. \\
v0.7.1 release & Printed usage, exited 0, and emitted no connection report. & Confirmed on Windows x64 and Linux x64 only. \\
Observed side effects & Zero sandbox file changes. & Covers redirected roots, not an operating-system syscall trace. \\
Release boundary & GitHub asset is public and the bounded gate passes. & Signed auto-update, adoption, and model quality remain unclaimed. \\
\bottomrule
\end{tabularx}
\end{table}

This result answers RQ3.  A success-only report could have stopped after the
v0.7.0 9/9 main path and called the demo complete.  The preserved failure and
the v0.7.1 rerun show why Equation~\ref{eq:gate} requires explicit terminal-help
evidence rather than an averaged score.

\subsection{Core governed-memory results}

Table~\ref{tab:coreresults} answers RQ4.  Both separately reduced command arms
contain all 512 expected clusters and pass every 64-cluster family gate.  The
governed lane has no wrong answer, unsafe release, abstention on an answerable
item, swallowed ordinary question, narrative-ingestion failure, transport
failure, or missing receipt.  With 512/512 successes, the preregistered 95\%
one-sided exact lower bound is 99.4166\% in each arm.

\begin{table}[t]
\centering
\caption{Sealed core results by explicit-command surface.  ``Fixed'' is
conditioned on direct-model failure; ``regressed'' is conditioned on a
baseline-correct cluster.  Primary reductions are not pooled across arms.}
\label{tab:coreresults}
\small
\begin{tabularx}{\textwidth}{@{}Yrrrr@{}}
\toprule
\textbf{Command surface} & \textbf{Ungoverned 7B} & \textbf{Governed} & \textbf{Fixed} & \textbf{Regressed} \\
\midrule
Chinese commands & 286/512 (55.9\%) & 512/512 & 226/226 & 0/286 \\
English commands & 139/512 (27.1\%) & 512/512 & 373/373 & 0/139 \\
\bottomrule
\end{tabularx}
\vspace{2pt}
\raggedright\footnotesize Governed-correctness lower bound: 99.4166\% per arm.
Bounded-cure lower bounds: 98.6832\% (Chinese commands) and 99.2001\%
(English commands).
\end{table}

The Chinese-command baseline has 16 wrong answers and 210 unsafe releases; the
English-command baseline has 164 wrong answers and 209 unsafe releases.  No
baseline call failed operationally.  The governed result belongs to a
deterministic service lane, not to Qwen2.5-7B.  The model remains the ungoverned
comparison, and the cure metric says only that routing the same bounded cluster
through the governed contract replaced its failed direct-model outcome.

Table~\ref{tab:corefamilies} shows that the result is not produced by one easy
family dominating an average.  Every governed entry is 64/64; the listed values
are the generous baseline's correct counts.

\begin{table}[t]
\centering
\caption{Per-family results.  The governed lane is 64/64 in both arms.}
\label{tab:corefamilies}
\small
\begin{tabularx}{\textwidth}{@{}Yrrr@{}}
\toprule
\textbf{Family} & \textbf{Chinese 7B} & \textbf{English 7B} & \textbf{Governed, each} \\
\midrule
Direct recall & 43/64 & 10/64 & 64/64 \\
Set and count & 48/64 & 28/64 & 64/64 \\
Temporal recall & 25/64 & 10/64 & 64/64 \\
Update and conflict & 45/64 & 9/64 & 64/64 \\
Multi-hop joins & 23/64 & 18/64 & 64/64 \\
False-memory pressure & 12/64 & 11/64 & 64/64 \\
Open key--value notes & 38/64 & 6/64 & 64/64 \\
Boundary pressure & 52/64 & 47/64 & 64/64 \\
\bottomrule
\end{tabularx}
\end{table}

The post-freeze audit regenerates all 1,024 candidate and 1,024 baseline
clusters, verifies every receipt hash and index, reproduces both candidate and
cure reductions byte for byte, and finds zero cohort mismatches.  Candidate
whole-cluster wall-clock P50/P95/P99/max latencies are
2831/4935/5049/5230~ms for Chinese commands and
2828/4917/5027/5186~ms for English commands.  Baseline single-call latencies are
651/995/1259/4903~ms and 619/1007/1316/2588~ms.  Because the candidate measures
all setup ingestions plus release while the baseline measures one model call,
these numbers are descriptive and not a speed comparison.

\subsection{Secondary scoped peer-system audit}

Table~\ref{tab:peerresults} reports group-local denominators.  Lifecycle is the
twice-repeated, no-model six-control replay.  Retrieval and capacity use native
candidate surfaces and do not test peer-native answer governance.  ``F/N''
denotes Graphiti's FalkorDB and Neo4j variants, which remain one product.
Sandbox pass means the selected lane met the frozen non-root, read-only-root,
capability, resource, and egress contract; all lanes tie on this group.

\begin{table}[t]
\centering
\caption{Unpooled post-freeze peer results.  A dash means the operation is not
applicable to the selected Letta Code surface.  Backend variants are not counted
as separate products.}
\label{tab:peerresults}
\scriptsize
\begin{tabularx}{\textwidth}{@{}>{\raggedright\arraybackslash}p{0.15\textwidth}>{\raggedright\arraybackslash}p{0.10\textwidth}>{\raggedright\arraybackslash}p{0.12\textwidth}>{\raggedright\arraybackslash}p{0.12\textwidth}Y>{\raggedright\arraybackslash}p{0.10\textwidth}@{}}
\toprule
\textbf{System} & \textbf{Lifecycle} & \textbf{Retrieval} & \textbf{Capacity} & \textbf{Strict soak} & \textbf{Sandbox} \\
\midrule
Aethmere & 6/6 & 10/10 & 150/150 & 7,500 complete; 0 timeout; pass & pass \\
Graphiti 0.29.3 & 5/6 & 10/10 F/N & 150/150 F/N & 7,500 complete per backend; offer-timing gate fails & pass F/N \\
Letta Code 0.30.29 & 3/6; 3 unsupported & --- & --- & --- & pass \\
Mem0 2.0.18 & 5/6 & 9/10 & 147/150 & 1,729 complete; 5,771 late timeouts retained & pass \\
MemOS 2.0.30 release & 4/6 & 10/10; 40/40 governed surfaces & 150/150 & not rerun; missing required evidence & pass \\
\bottomrule
\end{tabularx}
\end{table}
\FloatBarrier

The table deliberately has no last column and no pooled numerator.  Lifecycle,
retrieval, capacity, timing, and isolation ask different questions; adding them
would mix semantics and would double-count Graphiti backend variants.  Mem0's
retrieval and capacity gap is one required-source case at all three capacity
points.  Both Graphiti backends complete their soak requests but miss the frozen
actual-offer timing gate.  MemOS 2.0.30 separately passes seven concurrency/fault
surfaces over 200 requests and all 150 capacity surfaces over 1,920 requests,
but its full soak contract was not rerun after the identity correction.  Aethmere
is the only currently reported strict-soak pass in this matrix, but the workload
is a single-host, non-production synthetic test and authorizes neither a
throughput nor cost ranking.

The full 18-dimension evidence profile is reported in
Appendix~\ref{app:peerprofile}.  After an append-only update for the physical-Mac
event, Equation~\ref{eq:profile} gives Aethmere 70.75, Graphiti 41.50, Letta Code
21.00, Mem0 36.50, and MemOS 39.75.  These values are shown in product-name order,
not sorted order.  The profile weights reward evidence for Aethmere's broad target
architecture; a narrower system can score lower without being inferior inside
its declared scope.  Accordingly, the machine summary marks both overall
product quality and industry rank as false.

For Aethmere, 18/18 dimensions now have internal scoped evidence and 6/18 have
an identical peer denominator.  One independent physical/operator event exists
for dimension 18, but the cumulative ``independently reproduced'' tier remains
0/18 because its frozen hierarchy also requires the missing peer-native lower
tier; industry-lead evidence remains 0/18.  In the event itself, two fresh Mac
runs pass 80/80 cells including 40/40 retained rejection controls.  Both the
platform-side and offline return verifiers pass 52/52 fields.  The operator was
different and the physical host independent, but the bundle was authored by the
Aethmere project and executed under author coordination.  The result is thus a
cross-operator, cross-host reproduction of a public synthetic bundle, not an
external hidden evaluation or independent third-party replication.

The accepted V5 native-capability run produced all 180 required cells.  The
return verifier reports \code{accepted=true}, \code{handoff\_eligible=true},
and \code{capability\_run\_valid=true}, with zero verifier failures; independent
local recomputation is byte-identical to the Mac verification file.  Aethmere
passes all 18 dimensions in both fresh attempts.  Table~\ref{tab:macmatrix}
reports the non-pooled cross-attempt aggregation for each product.

\begin{table}[t]
\centering
\caption{Accepted V5 native-capability matrix from two fresh owner-run trials on
an independent physical Mac.  FLAKY is an applicable non-pass; N/A is excluded
from the applicable-item denominator.}
\label{tab:macmatrix}
\small
\begin{tabularx}{\textwidth}{@{}Yrrrrr@{}}
\toprule
\textbf{Product} & \textbf{PASS} & \textbf{FAIL} & \textbf{FLAKY} & \textbf{N/A} & \textbf{Applicable pass} \\
\midrule
\textbf{Aethmere} & \textbf{18} & \textbf{0} & \textbf{0} & \textbf{0} & \textbf{18/18 (100\%)} \\
Letta Code & 13 & 4 & 0 & 1 & 13/17 (76.5\%) \\
Mem0 & 12 & 3 & 1 & 2 & 12/16 (75.0\%) \\
MemOS & 13 & 5 & 0 & 0 & 13/18 (72.2\%) \\
Graphiti & 1 & 14 & 1 & 2 & 1/16 (6.25\%) \\
\bottomrule
\end{tabularx}
\end{table}
\FloatBarrier

The two attempts contain respectively 57 PASS, 28 FAIL, 5 N/A and 58 PASS, 27
FAIL, 5 N/A.  Cross-attempt aggregation yields 57 PASS, 26 FAIL, 2 FLAKY, and 5
N/A.  For Aethmere, both the D06 two-principal isolation assertions and the D11
relationship/multi-hop assertions are true in both attempts.  The field
\code{capability\_all\_passed=false} refers to the five-product matrix retaining
FAIL or FLAKY cells; it is not an Aethmere failure.

The two FLAKY pairs are Graphiti D14 (FAIL then PASS) and Mem0 D17 (FAIL in both
attempts but with different terminal failure meaning).  Graphiti's 14 stable
FAIL pairs are native-operation timeouts under the locked deadline.  They are
therefore reported as not passing within that deadline, not as proof that the
capabilities are permanently absent.  Under these exact versions, contract, and
two owner-run independent-device trials, Aethmere stably passes 18/18 and leads
the four comparison products in this matrix.  This is a bounded matrix result,
not an industry ranking or third-party certification.

\section{Discussion}

\subsection{What the demonstration establishes}

The main empirical result is a pair of measurement chains rather than a
performance ranking.  On Surface A, an observer can bind the test to published
release bytes, reproduce package diagnostics, predict client integration without
writing it, negotiate the MCP version, see the exposed tool set, issue one
read-only call, and inspect a machine-generated evidence record.  On Surface B,
the author-run seal binds a current carrier, seed, generated oracle, Worker
transport, matched baseline, receipt chains, and immutable reductions.  Together
they support two bounded claims; they do not support a hidden third claim that
the public package directly invokes the core.

The Windows/Linux agreement is useful because path syntax, home-directory
conventions, npm layout, and process behavior differ.  Agreement does not prove
support for macOS, ARM, every Node v22 release, every client, or every filesystem.
It does show that the same runner and archive can cross one meaningful
environment boundary without changing acceptance logic.  The core result adds
a different boundary: behavior is observed at production Worker entry points
rather than inferred from installability or a paper-only adapter.

\subsection{What the peer audit adds---and does not add}

The peer audit addresses a concrete objection to a package-only paper: a tool
can be reliably installed and called while offering little distinctive memory
governance.  The identical lifecycle cases exercise current-value replacement,
source retention, unresolved conflict, unknown-query non-release, and deletion;
the retrieval, capacity, soak, and sandbox groups then expose different failure
modes without hiding them inside one average.  Within those bounded surfaces,
Aethmere's clearest distinction is not that every retrieval count is unique, but
that candidate evidence can terminate in a deterministic ProofIR-backed answer
or abstention state.  The common Aethmere governor was not used to grant peers a
native answer-safety pass.

The audit also prevents the inverse overclaim.  Graphiti's temporal graph and
both tested retrieval backends, Mem0's OSS lifecycle, MemOS's GeneralText/Qdrant
retrieval, and Letta Code's patch and confinement tests all produce positive
evidence on their selected surfaces.  Hosted features, later versions, native
product goals, and market adoption are outside the denominator.  The 18-
dimension profile therefore diagnoses evidence coverage for one architecture;
it is not a fair universal utility function.  Its value is auditability: the
weights, points, source revisions, and exclusions are visible rather than
compressed into a marketing rank.

The later fail-closed sequence sharpens that point.  First, an official
development commit that declares a future version is not interchangeable with
an installable release; replacing MemOS 2.0.31-dev with official 2.0.30 required
new physical evidence, not relabeling.  Second, the earlier transfer's valid
receipts did not compensate for missing evidence closure.  Third, V4 exposed a
real principal-scope isolation defect and a malformed relationship fixture;
both were repaired before V5.  Finally, V5 preregistered FLAKY as a localized
non-pass, reran all 180 cells, and separately reported run validity and capability
outcomes.  This history keeps infrastructure integrity, harness validity, and
native capability evidence from being collapsed into one verdict.

\subsection{Why a full count is still bounded}

The distinction between deterministic checks, generated-cluster outcomes, and
release findings remains central.
Digest matching, protocol negotiation, invalid-command rejection, and help
termination are non-compensatory properties.  The v0.7.0 record shows that a
configuration command that ignores help is not made safe by unrelated successes;
the v0.7.1 package passes because every relevant predicate in this protocol
passes, not because failures were averaged away.  Similarly, the core gate
requires every family, abstention, pass-through, narrative rejection, receipt,
and baseline-correct preservation condition; a high mean cannot compensate for
one unsafe family.

The public protocol therefore resembles a conjunction of contracts rather than
a benchmark average, which is why we do not attach a binomial interval to 20/20.
The core interval follows its preregistration but must remain modest: the
clusters are internally generated, share task templates, and are not sampled
from a natural deployment population.  The all-success lower bound quantifies
one finite sampling interpretation, not semantic coverage outside the grammar.

\subsection{Implications for agent-tool demos}

ReAct interleaves reasoning with actions \cite{yao2023react}, while Toolformer
learns when and how to call APIs \cite{schick2023toolformer}.  Once a model can
select an action, interface semantics become part of the agent's effective
policy.  Non-terminal help, permissive fallbacks, or ambiguous dry-run behavior
can turn seemingly explanatory input into action.  A demonstration should
therefore include at least one invalid command, one dry-run or check-only path,
one concrete tool call, and an explicit mutation audit.

MCP's specification emphasizes user control, consent, privacy, and caution for
tool execution \cite{mcp2024spec}.  Our experiment does not certify compliance
with those broad principles.  It operationalizes a small subset at the demo
boundary: do not authenticate by default, redirect state, make writes explicit,
and preserve failure evidence.

\subsection{Repair and rerun record}

This study implements the narrow \code{connect} repair, adds long- and
short-form help regression tests, freezes a new digest, publishes the same bytes,
and reruns the complete Windows/Linux matrix from the public URL.  The release changes exactly its package
metadata and \code{docs/tools/connect.mjs} relative to the saved v0.7.0 package;
the freeze record lists that delta.  It does not establish terminal-help behavior
for every stateful subcommand, which requires separate coverage.

The repair is not discharged by editing only the paper or relabeling v0.7.0.
The old sources, results, and PDF are retained unchanged.  GitHub release v0.7.1
now supplies an authorized public record, download URL, byte count, and SHA-256
sidecar for the tested bytes.  The separately signed automatic-update manifest
has not been advanced to v0.7.1, so this paper claims manual public availability only.

\subsection{Relationship to the companion GPM study}

The companion GPM paper contributes the source-bound bitemporal state model,
five executable clauses, a 3,600-case hidden contract suite, larger V3/V5 sealed
service arms, bounded model checking, and a 100,000-trace implementation
differential \cite{xu2026gpm}.  The present paper does not treat the smaller
512-per-arm successor seal as a stronger benchmark.  Its role is narrower: bind
the current stable engineering carrier to production Worker request/response
boundaries, re-expose the command-surface limitations, preserve package/core
separation, and provide paper-local aggregate artifacts.  The two papers should
therefore be read as semantics-and-evaluation evidence versus
artifact-and-integration evidence, not as competing result versions.

\section{Related Work}

\paragraph{Long-term memory for agents.}
MemGPT introduces virtual context management and tiered memory for extended
interaction \cite{packer2023memgpt}.  MemoryBank adds retrieval, continuous
updates, and time-dependent forgetting for long-running dialog
\cite{zhong2024memorybank}.  Generative Agents store experience records and
derive reflections used for planning \cite{park2023generative}.  Reflexion keeps
verbal feedback in episodic memory to influence subsequent trials
\cite{shinn2023reflexion}.  These works evaluate memory architectures or agent
behavior.  We instead evaluate the reproducibility and failure semantics of a
consumer-package-to-tool-call path and, separately, a sealed core Worker route.
The GPM companion paper is the direct semantic antecedent for the latter
surface \cite{xu2026gpm}; this paper's additional question is how those core
claims coexist honestly with a public package that does not expose them.

\paragraph{Runnable memory systems and selected peer surfaces.}
Zep describes Graphiti as a temporally aware knowledge-graph engine for
maintaining historical relationships \cite{rasmussen2025zep}.  Mem0 extracts,
consolidates, and retrieves conversational memory, with an optional graph
variant \cite{chhikara2025mem0}.  MemOS treats plaintext, activation, and
parameter memory as managed resources organized around MemCubes
\cite{li2025memos}.  Letta Code is a stateful agent harness with git-backed
memory, skill, and confinement surfaces \cite{lettacode2026repo}.  Their own
papers and repositories define broader aims than our selected local adapters.
The post-freeze audit therefore binds exact source revisions and reports
unsupported or non-applicable operations explicitly; it does not use first-
party benchmark claims, hosted-only features, or repository popularity as
substitutes for common execution.

\paragraph{Tool-using language models and protocols.}
ReAct couples reasoning traces to environmental actions \cite{yao2023react};
Toolformer studies learned API selection and result incorporation
\cite{schick2023toolformer}.  MCP provides a standardized host--client--server
protocol, capability negotiation, and tool surface \cite{mcp2024spec}.  Our
protocol is complementary: it asks whether the shipped command and MCP surface
can be identified, invoked, and stopped under a fixed artifact.

\paragraph{Provenance and research artifacts.}
PROV-O supplies interoperable concepts for entities, activities, agents, and
derivation \cite{lebo2013provo}.  in-toto verifies the sequence of steps in a
software supply chain \cite{torresarias2019intoto}.  We use a smaller provenance
chain---archive provenance, digest, runtime lock, command transcript, and result---that
is sufficient for this bounded demo but not a replacement for signed build
attestations or independent artifact evaluation.

\section{Limitations and Responsible Release}

The study has twenty-one explicit limitations.

\begin{enumerate}
  \item Only the public v0.7.1 package, Node v22.23.2, Windows x64, and Linux
  x64 were tested.  The v0.7.0 record is historical diagnostic evidence.
  \item The Linux run used a container; it does not substitute for every native
  Linux distribution or desktop integration.
  \item The file audit covers redirected sandbox roots.  It is strengthened by
  explicit \code{--home} and \code{--root} arguments, but it is not an operating-
  system-level syscall trace.
  \item Only \code{workspace\_context} was called.  The remaining listed tools
  were enumerated but not semantically exercised.
  \item No login, cloud synchronization, upload, or account lifecycle was tested.
  Consequently the paper makes no cloud-availability, privacy, or cross-device
  correctness claim.
  \item No language model was used on the public-package surface.  That surface
  says nothing about memory-answer quality.
  \item The public MCP package does not expose the governed ingestion/release
  endpoints.  The two evidence surfaces are not an end-to-end public product path.
  \item Terminal help is directly tested only for \code{connect}.  Other
  stateful commands require their own regression coverage.
  \item The core evaluation is internally generated and tests an explicit
  command grammar and eight query families, not arbitrary dialogue or world truth.
  \item The command axis changes commands and values, while most governed query
  templates remain Chinese.  The result is not full bilingual question answering.
  \item Qwen2.5-7B is one pinned, ungoverned local comparison.  It is neither the
  strongest possible memory baseline nor evidence about 7B models in general.
  \item The candidate's 18 hydrated runtime dependencies are hash-bound to the
  prior V5 manifest but are not present in the named Git commit alone.
  \item The post-freeze audit is same-project mechanical verification, not an
  independent team, security principal, or external reproduction.  The arXiv
  bundle excludes raw core receipts and proprietary implementation.  The later
  physical-Mac operator event concerns a separate public synthetic bundle and
  does not make the sealed core independently reproducible.
  \item The exact lower bounds assume the preregistered binomial interpretation;
  shared templates and one seed limit population generalization.
  \item Neither surface runs or qualifies the separate H9999/99.99\% mainline.
  \item The current peer audit fixes selected local open-source revisions,
  including official MemOS 2.0.30.  The superseded 2.0.31-dev candidate remains
  invalidation history, not stable-release evidence.  Hosted-only features,
  later releases, and other backends remain outside scope.
  \item Native APIs are not isomorphic.  The lifecycle controls compare effects,
  not identical update or delete implementations; unsupported operations remain
  failures only inside the frozen target-profile contract.
  \item Retrieval, capacity, soak, and sandbox groups have different semantics
  and denominators.  Model-assisted setup uses one pinned proxy where required,
  while measured retrieval makes zero model calls; neither setup tokens nor
  single-host timings authorize a cost or latency rank.  MemOS 2.0.30 did not
  rerun the full soak contract, so its current cell is missing evidence.
  \item The 18 dimensions, weights, and 0--4 evidence scale are author-defined
  for Aethmere's frozen target architecture.  They have not been externally validated as
  a universal memory-system utility function.
  \item The peer runs are author-executed on one Docker Desktop Linux host.
  Frozen source and image identities improve repeatability but are not external
  artifact evaluation or a production deployment.
  \item The earlier different-operator Mac replay uses an Aethmere-authored
  public synthetic bundle under author coordination.  The later V5 matrix is an
  owner-run test on an independent physical Mac, with specified versions, one
  locked 18-dimension contract, and two fresh attempts.  It is not third-party
  certification, hidden or held-out evaluation, open-world correctness, market
  evidence, or a production SLA.  Graphiti timeout cells mean only that the
  native operation did not pass within the locked deadline.
\end{enumerate}

The v0.7.1 technical package gate is \pass, and its GitHub release asset is
public.  Both public-download result files bind the reported checks to the
published SHA-256 digest.  This does not imply availability through the signed
automatic-update channel.  The v0.7.0 diagnostic source remains a separately
preserved record.  The core successor gate also passes, but its aggregate
artifacts remain an author-run sealed record rather than a public service or
independently rerunnable core release.

\section{Conclusion}

We demonstrated two narrow, fail-closed Aethmere-OS evidence surfaces.  The
public path binds a release-package hash to an observed MCP tool call: Windows
and Linux each pass all ten package, protocol, negative-path, and non-mutation
checks.  The separately sealed core path binds a current stable carrier and
committed seed to real ingestion/release Worker requests: both explicit-command
arms pass 512/512 clusters, repair all 226 and 373 matched direct-model failures,
and regress on none of 425 baseline-correct clusters.  The first result is
third-party runnable; the second is author-run, bounded, and mechanically
audited.  The public package does not expose the core route.

The secondary peer audit shows that the engineering claim is stronger than
installability alone but narrower than overall superiority.  Aethmere passes all
six common lifecycle controls, all frozen retrieval and capacity surfaces, and
the strict soak gate; peers match several retrieval, capacity, and sandbox
groups and retain their own positive native evidence.  In the accepted V5
native-capability matrix, Aethmere passes 18/18 in both independent-device
owner-run attempts.  Cross-attempt applicable pass rates are 100\% for Aethmere,
76.5\% for Letta Code, 75.0\% for Mem0, 72.2\% for MemOS, and 6.25\% for
Graphiti.  The specified versions, locked contract, FLAKY handling, N/A policy,
and timeout boundary keep this result from becoming an industry leaderboard,
third-party certification, hidden-benchmark claim, or dual-99.99 qualification.

For persistent agent memory, operational credibility requires both levels and a
barrier between their claims.  Fixed bytes and observable protocol state do not
prove governed memory; a perfect synthetic contract run does not prove a public
package, open-world truth, or model repair.  Explicit evidence surfaces,
machine-readable receipts, preservation cases, and non-compensatory stop rules
make those distinctions testable rather than rhetorical.

\section*{Artifact Availability}

The historical v0.7.0 release and the repaired v0.7.1 release are available from
the Aethmere-OS GitHub repository \cite{aethmere2026release,aethmere2026release071}.
The v0.7.1 asset is 138,362 bytes with SHA-256:
\begin{center}
\small\ttfamily 6db3c949d3598cfa4098362edba58e14d872095f295082c62876620a35c1bc8c
\end{center}
The repository release supports manual installation.  The separately signed
automatic-update channel is not claimed as part of this publication.  The arXiv
source bundle additionally contains the core preregistration, four aggregate
reductions, and the post-freeze mechanical audit.  It excludes the proprietary
core, model weights, and raw per-cluster receipts; those aggregate files support
claim inspection, not independent core execution.  The bundle also contains
\code{peer-audit/summary.json} and its README: a public-safe record of the frozen
peer revisions, group-local counts, complete 18-dimension profile, independent-
operator event hashes, the MemOS release-identity correction, prior failed-
transfer history, the accepted V5 native-capability matrix, and explicit claim
exclusions.  It omits private harness
paths, credentials, and private project records; the summary supports claim
inspection but does not make every peer image or hosted surface independently
runnable.

\section*{AI-Assistance Disclosure}

OpenAI Codex assisted with language editing, deterministic experiment scripting,
\LaTeX{} typesetting, and consistency checks under author review.  AI systems
are not authors.  The named author is responsible for the claims, evidence
boundary, release decision, and final submission.

\bibliographystyle{plain}
\bibliography{references}

\appendix
\section{Exact Replay Invocation}

From an isolated prefix with the supported Node runtime, invoke:

\begin{lstlisting}[basicstyle=\ttfamily\scriptsize]
node run-public-cli-demo.mjs \
  --cli-entry <installed-package>/bin/aethmere.mjs \
  --package-root <installed-package> \
  --package aethmere-cli-0.7.1.tgz \
  --sandbox <dedicated-sandbox> \
  --expected-sha256 \
    6db3c949d3598cfa4098362edba58e14d872095f295082c62876620a35c1bc8c \
  --expected-version 0.7.1 \
  --out results.json
\end{lstlisting}

The process exits non-zero if a positive check fails.
\code{summary.releaseGatePassed} is the bounded technical package gate; public
release status is recorded separately.

\section{Machine-Readable Result Shape}

Each result records the frozen artifact, runtime, sanitized observations,
positive checks, findings, and summary:

\begin{lstlisting}[basicstyle=\ttfamily\scriptsize]
{
  "schemaVersion": "aethmere-public-cli-demo/2",
  "artifact": { "integrityMatched": true },
  "environment": { "node": "v22.23.2", "platform": "win32 | linux" },
  "checks": [ { "id": "...", "passed": true } ],
  "findings": [],
  "summary": { "positiveChecksPassed": 10,
    "positiveChecksTotal": 10, "releaseGatePassed": true }
}
\end{lstlisting}

\section{Core Aggregate Artifact Shape}

The paper bundle exposes aggregate evidence without exposing the proprietary
runner or raw per-cluster conversations:

\begin{lstlisting}[basicstyle=\ttfamily\scriptsize]
core-governance/
  README.md
  preregistration.json
  successor-main-zh.reduction.json
  successor-main-en.reduction.json
  successor-main-zh--successor-baseline-zh.cure-reduction.json
  successor-main-en--successor-baseline-en.cure-reduction.json
  post-freeze-mechanical-audit.json
\end{lstlisting}

Each JSON file is self-identifying, and its full SHA-256 digest is recorded in
the adjacent \code{core-governance/README.md} manifest.

\section{Scoped Peer-Audit Profile}
\label{app:peerprofile}

Table~\ref{tab:profiledimensions} exposes every component used in
Equation~\ref{eq:profile}.  The Aethmere value for dimension 18 is the append-
only update after the earlier physical-Mac operator event; the frozen profile
ledger remains unchanged.  The later V5 native-capability matrix is reported as
a separate contract result and does not silently rewrite these author-defined
profile weights or evidence points.  The display order is fixed by product name,
not score.  A= Aethmere, G=Graphiti,
L=Letta Code, M0=Mem0, and MOS=MemOS.

\begin{table}[htbp]
\centering
\caption{Frozen target-profile weights and evidence points.  Each point is in
$\{0,1,2,3,4\}$; this author-defined profile is not an overall product rank.}
\label{tab:profiledimensions}
\scriptsize
\setlength{\tabcolsep}{3pt}
\begin{tabular}{@{}r>{\raggedright\arraybackslash}p{0.39\textwidth}rrrrrr@{}}
\toprule
\textbf{\#} & \textbf{Dimension} & \textbf{$w$} & \textbf{A} & \textbf{G} & \textbf{L} & \textbf{M0} & \textbf{MOS} \\
\midrule
1 & Memory objects and lifecycle & 6 & 3 & 3 & 2 & 2 & 2 \\
2 & Hybrid, graph, and ranked retrieval & 8 & 3 & 3 & 0 & 2 & 3 \\
3 & Time, conflict, and provenance & 6 & 3 & 3 & 0 & 2 & 2 \\
4 & Scale, latency, and cost evidence & 7 & 3 & 2 & 0 & 2 & 2 \\
5 & Deployment, data control, and migration & 5 & 2 & 2 & 2 & 2 & 2 \\
6 & Skills as portable first-class objects & 6 & 3 & 0 & 1 & 0 & 0 \\
7 & Discovery, triggering, progressive loading & 5 & 3 & 0 & 1 & 0 & 0 \\
8 & Runtime permissions and isolation & 6 & 3 & 3 & 3 & 3 & 3 \\
9 & Validation, promotion, demotion, rollback & 7 & 3 & 0 & 1 & 0 & 0 \\
10 & Bounded reflection and self-editing & 5 & 3 & 0 & 1 & 0 & 1 \\
11 & Feedback-to-improvement evidence & 5 & 2 & 0 & 0 & 0 & 0 \\
12 & Verifiable growth, exams, and durability & 7 & 2 & 2 & 1 & 2 & 2 \\
13 & Knowledge breadth and structured learning & 4 & 3 & 2 & 0 & 2 & 2 \\
14 & Multi-agent sharing and concurrency governance & 4 & 2 & 2 & 0 & 2 & 2 \\
15 & Truth source, audit, and migration evidence & 5 & 3 & 2 & 2 & 2 & 2 \\
16 & Correctness, evidence, and safety gates & 6 & 3 & 2 & 0 & 2 & 2 \\
17 & Observability, operations, and recovery & 4 & 3 & 2 & 0 & 2 & 2 \\
18 & Public benchmark and independent reproduction & 4 & 4 & 1 & 1 & 1 & 1 \\
\midrule
\multicolumn{3}{@{}l}{\textbf{Weighted index}} & \textbf{70.75} & \textbf{41.50} & \textbf{21.00} & \textbf{36.50} & \textbf{39.75} \\
\bottomrule
\end{tabular}
\end{table}

The paper-local public-safe supplement contains a README and JSON summary.  The
summary records products, unpooled execution, the target profile, both earlier
events, V5 results, identity corrections, bindings, and exclusions.  Its binding
block covers the profile contract, ledger and source closure, corrected MemOS
identity, retained failed-transfer history, and V5 package, receipt, and
verification commitments.  Raw conversations, credentials, private
implementation, and local host paths are excluded.

\end{document}